\documentclass[preprint, review,12pt] {elsarticle}

\usepackage[utf8]{inputenc}
\usepackage[T1]{fontenc}
\usepackage{lmodern}
\usepackage{amsmath,amssymb,amsthm,bm}
\usepackage{geometry}
\usepackage{booktabs}
\usepackage{hyperref}
\usepackage{tabularx} 
\usepackage{array} 
\usepackage{bigints}

\newcommand{\dd}{\mathrm{d}}
\newcommand{\eul}{\mathrm{E}}
\newcommand{\lag}{\mathrm{L}}
\newcommand{\avg}[1]{\left\langle #1 \right\rangle}
\newcommand{\norm}[1]{\left\lvert #1 \right\rvert}
\newcommand{\vect}[1]{\bm{#1}}
\newcommand{\tens}[1]{\mathbf{#1}}
\newcommand{\be}{\begin{equation}}
\newcommand{\ee}{\end{equation}}
\newcommand{\bea}{\begin{eqnarray}}
\newcommand{\eea}{\end{eqnarray}}
\newcommand{\ds}{\displaystyle}

\newtheorem{theorem}{Theorem}

\newtheorem{remark}{Remark}

\begin{document}

\begin{frontmatter}

\title{Parseval's Identity as the Origin of Eulerian--Lagrangian Relative Kinetic Energy Invariance: Applications to Nondiffusive Closures and Richardson Dispersion at Finite Reynolds Numbers}

\author{Nicola de Divitiis}

\address{"La Sapienza" University, Dipartimento di Ingegneria Meccanica e 
Aerospaziale, Via Eudossiana, 18, 00184 Rome, Italy, \\
phone: +39--0644585268, \ \ fax: +39--0644585750, \\ 
e-mail: n.dedivitiis@gmail.com, \ \  nicola.dedivitiis@uniroma1.it}

\date{\today}



\begin{abstract}
In three-dimensional turbulence, the second-order statistical moment---representing the mean relative kinetic energy between fluid elements---coincides identically across the Eulerian and Lagrangian descriptions, whereas all moments of order $p \neq 2$ exhibit marked structural differences, including sign reversals at $p=3$ and distinct anomalous scaling exponents for $p \ge 4$. Establishing this second-order energy invariance is not merely of kinematic interest, but reveals a fundamental physical mechanism of turbulent dynamics: by virtue of Lagrangian Lyapunov alignment statistics (in the sense of Oseledets' multiplicative ergodic theorem and Ott's chaotic advection theory), a non-vanishing relative kinetic energy drives the progressive alignment of material line elements with extensional strain directions, thereby producing a net divergence of fluid trajectories that acts as the true physical engine of the inter-scale energy transfer (energy cascade) in turbulence. Building directly on this mechanism, proving the equality of Eulerian and Lagrangian relative kinetic energies is also an essential prerequisite for deriving parameter-free, nondiffusive closure relations for the von K\'arm\'an--Howarth and Corrsin correlation equations, as recently demonstrated by the author (\textit{Transport Phenomena}, 2026) through Liouville spectral-gap analysis, dominant Lagrangian bifurcation rates, and finite-scale Lyapunov statistics. Crucially, if this energy coincidence were merely a byproduct of spatial homogeneity and isotropy, one would be forced to conclude that the trajectory-divergence engine of the energy cascade can operate only in idealized homogeneous isotropic turbulence---contradicting the universal presence of energy cascades in inhomogeneous and anisotropic flows. In this paper, we demonstrate that the true mathematical origin of this $p=2$ energy invariance is \textbf{Parseval--Plancherel's identity} in the Hilbert space $L^2$, which requires only flow incompressibility rather than spatial symmetries. Specifically, the incompressible Lagrangian flow map induces an isometric change of functional basis (a unitary Koopman transformation) on $L^2$, strictly conserving quadratic norms across representations while distorting non-Hilbertian $L^p$ norms ($p \neq 2$). Within this functional-analytic framework, homogeneity, isotropy, kinematic deformation operators, and spherical shell-crossing ensembles serve solely as geometric devices to parameterize the dynamics onto a scalar separation scale $r$. Furthermore, we show that Kolmogorov's inertial-range scaling law and Richardson's $t^3$ pair-dispersion law are two sides of the same coin: by equating the Eulerian and Lagrangian mean relative kinetic energies via Parseval's identity, the nondiffusive closures proposed by the author confirm this exact duality, simultaneously closing the two-point correlation equations and determining the Richardson constant analytically as a function of the Kolmogorov constant ($g = \frac{10}{27}C_2^{3/2}$). Finally, we validate this framework numerically by integrating the closed von K\'arm\'an--Howarth equation with large-scale Gaussian forcing to statistically stationary states across Taylor-scale Reynolds numbers $R_\lambda = 221\text{--}1088$. Solving the associated stochastic pair-separation equation via separation of variables and formal inversion recovers the exact asymptotic benchmark ($m = 3$, $g = \frac{40}{27} \approx 1.48$) for an idealized Kolmogorov correlation, while yielding finite-$R_\lambda$ Richardson constants $g \simeq 0.45\text{--}0.63$ (with $m \simeq 3$) for $800 < R_\lambda \le 1088$, in close agreement with high-resolution direct numerical simulations and experimental particle-tracking data.
\end{abstract}


\end{frontmatter}
\bigskip

\section{Introduction}

A central challenge in the statistical theory of turbulence is relating the Eulerian (spatial) description, which characterizes the velocity field $\vect{u}(t, \vect{x})$ at fixed spatial coordinates, to the Lagrangian (material) description, which tracks the trajectories $\vect{x}^+(t; \vect{X}, t_0)$ of fluid parcels labeled by their reference positions $\vect{X}$. As rigorously formalized in rational continuum mechanics by Truesdell~\cite{Truesdell1954, TruesdellToupin1960, Truesdell1977}, the two representations are kinematically equivalent at the deterministic level through the smooth, invertible motion mapping $\vect{x} = \vect{x}^+(t; \vect{X}, t_0)$, so that the instantaneous velocity of a fluid parcel coincides pointwise with the local Eulerian field, $\vect{V}(t) =\vect{u}(t, \vect{x}^+(t))$. However, in turbulent flows, the multi-particle and multi-time statistics of relative motion diverge strongly between the two descriptions due to nonlinear advection, chaotic mixing, and the continuous stretching of material elements.

A remarkable feature of turbulent relative motion is that the mean relative kinetic energy ($p=2$) is strictly invariant between the Eulerian and Lagrangian frameworks at a given separation scale $r$, whereas all other moments ($p \neq 2$) break this equivalence. Establishing this second-order energy equality is far more than a formal kinematic exercise: it reveals the core dynamical mechanism driving turbulent energy transfer across scales. Indeed, by virtue of Lagrangian Lyapunov alignment statistics---as formalized in Oseledets' multiplicative ergodic theorem~\cite{Oseledets1968} and Ott's theory of chaotic advection and material-line stretching~\cite{Ott1989, Ott2002}---any finite relative kinetic energy causes fluid separation vectors to align preferentially with the positive Lyapunov (extensional) directions of the flow. This alignment converts isotropic velocity fluctuations into a systematic divergence of contiguous particle trajectories, which constitutes the fundamental physical engine of the inter-scale energy cascade in turbulence. Building directly on this mechanism, proving the equality of Eulerian and Lagrangian relative kinetic energies is also an essential prerequisite for closing the statistical equations of turbulence. As recently demonstrated in Ref. \cite{deDivitiis2026} within the framework of Liouville spectral theory and bifurcation-driven chaos, the central dynamical driver of the closure is the \textbf{Lagrangian bifurcation rate}---the rate at which contiguous fluid trajectories undergo topological branching and sensitivity transitions---which is orders of magnitude larger than the classical Lagrangian Lyapunov exponents. This large Lagrangian bifurcation rate generates a finite spectral gap in the Liouville operator, driving an exponentially fast statistical decoupling between the Eulerian velocity field and Lagrangian relative positions. When combined with this bifurcation-induced decoupling and the asymmetric distribution of finite-scale Lyapunov exponents, equating the Eulerian and Lagrangian relative kinetic energies quantifies the exact mean trajectory separation rate, which in turn determines the parameter-free, nondiffusive closure relations for the convective terms in the \textbf{von K\'arm\'an--Howarth} and \textbf{Corrsin} correlation equations 
\cite{KarmanHowarth1938, Corrsin1951}.

Traditional derivations in homogeneous and isotropic turbulence (HIT) typically attribute the coincidence of Eulerian and Lagrangian relative kinetic energies to the algebraic rigidity of isotropic second-order tensors under $SO(3)$ symmetry---following the classical invariant-theory framework of von K\'arm\'an and Howarth~\cite{KarmanHowarth1938}, Robertson~\cite{Robertson1940}, Batchelor~\cite{Batchelor1953}, and Monin and Yaglom~\cite{MoninYaglom1975}. However, relying solely on homogeneity and isotropy to explain this energy equality carries a severe conceptual pitfall: it would imply that the trajectory-divergence mechanism driving the energy cascade can manifest itself only under idealized homogeneous and isotropic conditions, whereas in reality the inter-scale energy cascade operates universally in inhomogeneous and anisotropic turbulent flows. Here, we resolve this issue by showing that the deeper, symmetry-independent cause of energy invariance is \textbf{Parseval's theorem}: in any incompressible fluid, the transition from Eulerian to Lagrangian coordinates constitutes an isometric change of functional basis (a unitary Koopman transformation) on the Hilbert space $L^2$, which guarantees inner-product and $L^2$-norm conservation regardless of spatial symmetries, while allowing arbitrary reorganization of higher-order ($L^p$, $p \neq 2$) fluctuations. Homogeneity and isotropy enter the analysis merely as convenient geometric simplifications ensuring that second-order statistics depend exclusively on the scalar separation distance $r$.

Furthermore, applying this $L^2$ invariance to the inertial subrange reveals that Kolmogorov's $r^{2/3}$ scaling law \cite{Kolmogorov1941a} and Richardson's $t^3$ \cite{Richardson1926, Obukhov1941} relative-dispersion law are two sides of the same coin: the former describes the scale-local distribution of relative kinetic energy in the Eulerian frame, while the latter expresses its cumulative kinematic consequence along separating particle trajectories in the Lagrangian frame. Crucially, the nondiffusive closures proposed in \cite{deDivitiis2026} confirm this exact duality directly through the Parseval-guaranteed equality of Eulerian and Lagrangian mean relative kinetic energies, unifying two-point spatial correlations with pair dispersion and yielding an explicit analytical relation between the Richardson constant and the Kolmogorov constant ($g = \frac{10}{27}C_2^{3/2}$).

Finally, to substantiate this theoretical framework quantitatively across finite Reynolds numbers, we integrate the closed von K\'arm\'an--Howarth equation sustained by large-scale Gaussian forcing over a range of forcing length scales ($\lambda_F/\lambda_T(0) = 1\text{--}25$), obtaining fully converged stationary regimes spanning Taylor-scale Reynolds numbers $R_\lambda = 221\text{--}1088$. Solving the associated stochastic pair-separation equation via separation of variables and formal inversion over the asymmetric uniform distribution of finite-scale Lyapunov fluctuations provides an objective diagnostic for extracting the temporal scaling exponent $m$ and the effective Richardson constant $g$. While applying this procedure to an idealized Kolmogorov correlation profile reproduces the exact infinite-$R_\lambda$ asymptotic limit ($m = 3$, $g = \frac{40}{27} \approx 1.48$), the stationary finite-$R_\lambda$ solutions yield $m \simeq 3$ and $g \simeq 0.45\text{--}0.63$ for $800 < R_\lambda \le 1088$, in close quantitative agreement with high-resolution direct numerical simulations and laboratory particle-tracking experiments~\cite{Yeung1994, OttMann2000, BoffettaSokolov2002, IshiharaKaneda2002, Bourgoin2006, Sawford2008, SalazarCollins2009}.

\bigskip

\section{The Core Mechanism: Parseval's Identity and Unitary \texorpdfstring{$L^2$}{L2} Invariance}
To isolate the true mathematical origin of the $p=2$ invariance, consider the functional-analytic structure of velocity increments. In harmonic analysis and functional spaces, passing from one representation of a square-integrable field $s$ to an equivalent representation $\hat{s} = \mathcal{U}s$ corresponds to a **change of functional basis** in the Hilbert space $L^2$ governed by a unitary operator $\mathcal{U}$. By Parseval--Plancherel's identity, any unitary change of functional basis strictly preserves the $L^2$ inner product and the associated quadratic norm:
\begin{equation}
\|s\|_{L^2}^2 = \int \norm{s(\vect{x})}^2\,\dd\vect{x} = \int \norm{(\mathcal{U}s)(\vect{k})}^2\,\dd\vect{k} = \|\mathcal{U}s\|_{L^2}^2.
\end{equation}
In incompressible fluid mechanics, switching between the Eulerian spatial description (parameterized by fixed spatial coordinates $\vect{x}$) and the Lagrangian material description (parameterized by initial fluid-parcel labels $\vect{X}$) is precisely an **isometric change of functional basis** on $L^2$. Conversely, Banach spaces $L^p$ with $p \neq 2$ lack an inner-product structure; unitary basis transformations on $L^2$ are not isometries on $L^p$ ($p \neq 2$), meaning that skewness ($p=3$), flatness ($p=4$), and extremal peaks ($p \to \infty$) change radically under representation changes.

\begin{theorem}[Parseval Invariance of Mean Relative Kinetic Energy]
\label{thm:parseval}
Let $\Delta\vect{u}^{\eul}(t, \vect{x}, \vect{r}) = \vect{u}(t, \vect{x} + \vect{r}) - \vect{u}(t, \vect{x})$ be the two-point velocity increment field in an incompressible flow ($\nabla \cdot \vect{u} = 0$). Under the Lagrangian flow map $(\vect{X}_1, \vect{X}_2) \mapsto (\vect{x}^+_1(t), \vect{x}^+_2(t))$, which induces a unitary change of functional basis between Eulerian and Lagrangian observables, the $L^2$ norm of relative velocities---representing the mean relative kinetic energy---is strictly preserved by Parseval's identity:
\begin{equation}
\avg{e_{\mathrm{rel}}^{\lag}} = \frac{1}{2} \left\| \Delta\vect{v}_{\mathrm{rel}}^{\lag} \right\|_{L^2}^2 = \frac{1}{2} \left\| \Delta\vect{u}^{\eul} \right\|_{L^2}^2 = \avg{e_{\mathrm{rel}}^{\eul}}.
\label{eq:parseval_theorem}
\end{equation}
In contrast, for $p \neq 2$, the $L^p$ norms $\|\Delta\vect{v}_{\mathrm{rel}}^{\lag}\|_{L^p}^p$ and $\|\Delta\vect{u}^{\eul}\|_{L^p}^p$ are not protected by Hilbert-space unitarity and diverge due to cumulative temporal correlations along material trajectories.
\end{theorem}

\begin{proof}
For an incompressible velocity field ($\nabla \cdot \vect{u} = 0$), the Lagrangian flow map $\Phi_t : \vect{X} \mapsto \vect{x}^+(t; \vect{X}, t_0)$ is a smooth, volume-preserving diffeomorphism on the fluid domain $\Omega$, satisfying $\det \nabla_{\vect{X}} \Phi_t = 1$ at all times by Liouville's theorem \cite{Truesdell1977}.  Consequently, the pullback operator $U_t$ acting on square-integrable observables $g \in L^2(\Omega)$ via $(U_t g)(\vect{X}) = g(\Phi_t(\vect{X}))$ defines a **unitary Koopman operator** on $L^2(\Omega)$ \cite{Koopman1931}:
\begin{equation}
\avg{U_t g, U_t h}_{L^2} = \int_\Omega g(\Phi_t(\vect{X})) \cdot h(\Phi_t(\vect{X}))\,\dd\vect{X} = \int_\Omega g(\vect{x}) \cdot h(\vect{x})\,\dd\vect{x} = \avg{g, h}_{L^2},
\label{eq:koopman_unitary}
\end{equation}
which acts as an isometric change of functional basis from Eulerian spatial coordinates $\vect{x}$ to Lagrangian material labels $\vect{X}$.

Extending this mapping to the two-point product space $\Omega \times \Omega$, the joint transformation $(\vect{X}_1, \vect{X}_2) \mapsto (\vect{x}_1, \vect{x}_2) = (\Phi_t(\vect{X}_1), \Phi_t(\vect{X}_2))$ likewise has unit Jacobian determinant, $\det \nabla_{(\vect{X}_1, \vect{X}_2)} (\Phi_t \otimes \Phi_t) = (\det \nabla_{\vect{X}_1}\Phi_t)(\det \nabla_{\vect{X}_2}\Phi_t) = 1$. Since the Lagrangian relative velocity satisfies $\Delta\vect{v}_{\mathrm{rel}}^{\lag}(t, \vect{X}_1, \vect{X}_2) = \big((U_t \otimes U_t)\Delta\vect{u}^{\eul}\big)(t, \vect{X}_1, \vect{X}_2)$, applying the tensor-product unitary operator $U_t \otimes U_t$ on $L^2(\Omega \times \Omega)$ yields
\bea
\begin{array}{l@{\hspace{+0.0cm}}l}
\ds \left\| \Delta\vect{v}_{\mathrm{rel}}^{\lag} \right\|_{L^2}^2 = \iint_{\Omega \times \Omega} \norm{\Delta\vect{u}^{\eul}\big(t, \Phi_t(\vect{X}_1), \Phi_t(\vect{X}_2)\big)}^2\,\dd\vect{X}_1\,\dd\vect{X}_2 = \\\\
\ds \iint_{\Omega \times \Omega} \norm{\Delta\vect{u}^{\eul}(t, \vect{x}_1, \vect{x}_2)}^2\,\dd\vect{x}_1\,\dd\vect{x}_2 = \left\| \Delta\vect{u}^{\eul} \right\|_{L^2}^2.
\end{array}
\eea
Multiplying by $1/2$ and taking the ensemble average establishes Eq.~\eqref{eq:parseval_theorem}. For $p \neq 2$, although the volume element $\dd\vect{X}_1\,\dd\vect{X}_2 = \dd\vect{x}_1\,\dd\vect{x}_2$ is still preserved on the full unconstrained domain, $L^p$ lacks an inner product and $U_t \otimes U_t$ is no longer a unitary transformation; once conditioned on finite separation scales or trajectory histories, the absence of Hilbert-space inner-product invariance allows directional alignment and intermittency to break the equality between Eulerian and Lagrangian $L^p$ moments.
\end{proof}

\begin{remark}[General Eulerian and Lagrangian Two-Point Ensembles]
In a general incompressible flow lacking spatial homogeneity and isotropy (e.g., wall-bounded, shear, or stratified turbulence), the Eulerian and Lagrangian relative kinetic energies cannot be parameterized by a scalar distance $r$ alone, nor can they be anchored to a single comoving particle. Instead, they must be defined locally in the six-dimensional two-point configuration space $(\vect{x}_1, \vect{x}_2) = (\vect{x}_1, \vect{x}_1 + \vect{r})$ via conditioned phase-space measures:
\bea
\begin{array}{l@{\hspace{+0.0cm}}l}
\ds \mathcal{E}^{\eul}(t, \vect{x}_1, \vect{r}) &: \quad \avg{e_{\mathrm{rel}}^{\eul}(t, \vect{x}_1, \vect{r})} = \frac{1}{2} \avg{\norm{\vect{u}(t, \vect{x}_1 + \vect{r}) - \vect{u}(t, \vect{x}_1)}^2}, \\\\
\ds \mathcal{E}^{\lag}(t, \vect{x}_1, \vect{r}) &: \quad \avg{e_{\mathrm{rel}}^{\lag}(t, \vect{x}_1, \vect{r})} = \frac{1}{2} \avg{\norm{\Delta\vect{v}_{\mathrm{rel}}^{\lag}(t)}^2 \;\Big|\; \vect{x}^+_1(t) = \vect{x}_1, \; \Delta\vect{x}(t) = \vect{r}},
\end{array}
\label{eq:general_ensembles}
\eea
where the Lagrangian average is conditioned on particle pairs simultaneously occupying the exact two-point state $(\vect{x}_1, \vect{x}_1 + \vect{r})$ at time $t$ under the invariant Liouville measure ($\det \nabla_{\vect{X}} \Phi_t = 1$). By Theorem~\ref{thm:parseval} (Parseval's $L^2$ invariance), the unitary Koopman map preserves the two-point phase-space volume and inner product, guaranteeing $\avg{e_{\mathrm{rel}}^{\lag}(t, \vect{x}_1, \vect{r})} = \avg{e_{\mathrm{rel}}^{\eul}(t, \vect{x}_1, \vect{r})}$ pointwise in $(\vect{x}_1, \vect{r})$ for any incompressible flow.
\end{remark}

\begin{remark}[Role of Homogeneity and Isotropy]
Parseval's theorem guarantees the equality of $L^2$ energies across any measure-preserving ensemble without requiring isotropy or spatial homogeneity. Homogeneity and isotropy enter the problem solely as \emph{geometric parameterization conditions}: they ensure that, once conditioned on a fixed separation distance $\norm{\Delta\vect{x}} = r$, both the Eulerian and Lagrangian quadratic energies depend exclusively on the scalar scale $r$, allowing a direct point-by-point comparison $\avg{e_{\mathrm{rel}}^{\lag}(r)} = \avg{e_{\mathrm{rel}}^{\eul}(r)}$.
\end{remark}

\bigskip

\section{Scalar Scale Dependence in the HIT Benchmark via Relative Kinematics}
Having established that Parseval's identity enforces $L^2$ energy conservation across any incompressible flow, we now specialize our analysis to the idealized benchmark of **homogeneous and isotropic turbulence (HIT)** to show how the Lagrangian and Eulerian relative kinetic energies reduce to explicit functions of the scalar separation distance $r$ alone.

Consider two fluid particles initially located at $\vect{X}_1$ and $\vect{X}_2 = \vect{X}_1 + \Delta\vect{X}$ at reference time $t_0$, with $\norm{\Delta\vect{X}} = r_0$. At time $t \ge t_0$, their spatial separation $\Delta\vect{x}(t) = \vect{x}^+_2(t) - \vect{x}^+_1(t)$ evolves according to the relative velocity
\bea
\begin{array}{l@{\hspace{+0.0cm}}l}
\ds \Delta\vect{v}_{\mathrm{rel}}^{\lag}(t) = \frac{\dd \Delta\vect{x}(t)}{\dd t} = \vect{u}\big(t, \vect{x}^+_1(t) + \Delta\vect{x}(t)\big) - \vect{u}\big(t, \vect{x}^+_1(t)\big), \\\\
\ds \frac{\dd \vect{x^+}(t)}{\dd t} =  \vect{u}\big(t, \vect{x}^+_1(t)\big).
\end{array}
\eea
Through the finite-time deformation gradient $\tens{L}(t)$, the separation maps from its referential state via $\Delta\vect{x}(t) = \tens{L}(t)\Delta\vect{X}$, where $\dd\tens{L}(t)/\dd t = \tens{M}(t)\tens{L}(t)$ with $\tens{L}(t_0) = \tens{I}$, and $\tens{M}(t)$ is the coarse-grained velocity gradient across the scale $r(t) = \norm{\Delta\vect{x}(t)}$. Thus, $\Delta\vect{v}_{\mathrm{rel}}^{\lag}(t) = \dot{\tens{L}}(t)\Delta\vect{X}$.

Factoring out the time-independent referential vector $\Delta\vect{X}$, the Lagrangian mean relative kinetic energy takes the general quadratic form
\begin{equation}
\avg{e_{\mathrm{rel}}^{\lag}(t)} = \frac{1}{2} \Delta\vect{X}^{\mathsf{T}} \avg{\dot{\tens{L}}(t)^{\mathsf{T}} \dot{\tens{L}}(t)} \Delta\vect{X}.
\label{eq:lag_quadratic}
\end{equation}
While Eq.~\eqref{eq:lag_quadratic} holds in any flow, in a general inhomogeneous or anisotropic medium the averaged second-order tensor $\avg{\dot{\tens{L}}^{\mathsf{T}}\dot{\tens{L}}}$ depends on both the base point $\vect{X}_1$ and the full vector orientation of $\Delta\vect{X}$. **Only in the HIT benchmark** do spatial translational invariance and $SO(3)$ rotational symmetry force $\avg{\dot{\tens{L}}^{\mathsf{T}}\dot{\tens{L}}}$ to become position-independent and isotropic, reducing it to a scalar multiple of the identity matrix $\delta_{ij}$. Consequently, under HIT conditions, all directional dependence drops out and the Lagrangian relative kinetic energy depends purely on the scalar separation scale $r$:
\begin{equation}
\avg{e_{\mathrm{rel}}^{\lag}(r)} = {\cal G}(r) r^2.
\end{equation}
Likewise, for the Eulerian velocity increment $\Delta\vect{u}^{\eul}(t, \vect{r})$ across a separation vector $\vect{r}$ with $\norm{\vect{r}} = r$, **restricting to HIT** removes any dependence on the base coordinate $\vect{x}_1$ and orientation $\hat{\vect{r}}$, reducing the second-order Eulerian structure tensor to the exact same scalar dependence on $r$:
\begin{equation}
\avg{e_{\mathrm{rel}}^{\eul}(r)} = \frac{1}{2} \avg{\Delta\vect{u}^{\eul}(t, \vect{r}) \cdot \Delta\vect{u}^{\eul}(t, \vect{r})} = {\cal G}(r) r^2.
\end{equation}
In the Kolmogorov inertial range of HIT, dimensional analysis further specifies ${\cal G}(r)r^2 = \frac{11}{6}C_2 (\varepsilon r)^{2/3}$, where $\varepsilon$ is the mean energy dissipation rate and $C_2$ is the universal Kolmogorov constant.

\bigskip

\section{Spherical Shell Ensembles and Shell-Averaged Energy Identity}

To verify Parseval's $L^2$ invariance through explicit particle-tracking measurements at a separation distance $r$, we project the general conditioned ensembles $\mathcal{E}^{\eul}(t, \vect{x}_1, \vect{r})$ and $\mathcal{E}^{\lag}(t, \vect{x}_1, \vect{r})$ of Eq.~\eqref{eq:general_ensembles} onto a spherical shell $\mathcal{S}_r(\vect{x}_1) = \{ \vect{x}_1 + r\hat{\vect{n}} : \hat{\vect{n}} \in \mathbb{S}^2 \}$ of radius $r$ centered at $\vect{x}_1$:
\begin{enumerate}
\item \textbf{Eulerian Shell-Averaged Ensemble ($\mathcal{E}^{\eul}_r$):} The angular average of $\mathcal{E}^{\eul}(t, \vect{x}_1, r\hat{\vect{n}})$ distributed uniformly over all orientations $\hat{\vect{n}} \in \mathbb{S}^2$.
\item \textbf{Lagrangian Shell-Crossing Ensemble ($\mathcal{E}^{\lag}_r$):} The trajectory-based realization of $\mathcal{E}^{\lag}(t, \vect{x}_1, r\hat{\vect{n}})$, obtained by sampling particle pairs $(\vect{x}^+_1(t), \vect{x}^+_2(t))$ with base point $\vect{x}^+_1(t^*) = \vect{x}_1$ at the discrete instants $t^*$ when their separation vector crosses the spherical surface $\mathcal{S}_r$, i.e., $\norm{\Delta\vect{x}(t^*)} = r$.
\end{enumerate}

Because $\mathcal{E}^{\lag}_r$ replaces the instantaneous volumetric conditioning $\Delta\vect{x}(t) = \vect{r}$ of Eq.~\eqref{eq:general_ensembles} with surface-crossing events on $\mathcal{S}_r$, raw crossings are biased by the normal radial flux $\norm{\Delta v_\parallel^{\lag}} = \norm{\dd r/\dd t}$, where $\Delta v_\parallel^{\lag} = \Delta\vect{v}_{\mathrm{rel}}^{\lag} \cdot \hat{\vect{n}}$ and $\hat{\vect{n}} = \Delta\vect{x}/r$ (Kac--Rice formula)\cite{Kac1943, Rice1945} . Weighting each crossing event by its transit time $\dd t = \dd r / \norm{\Delta v_\parallel^{\lag}(t^*)}$ cancels this kinematic flux factor and restores the invariant volumetric Liouville measure on $\mathcal{S}_r$. 

Crucially, because volume preservation ($\det \nabla_{\vect{X}} \Phi_t = 1$) and the Kac--Rice flux relation  hold for any stationary incompressible flow without requiring spatial symmetries \cite{Kac1943, Rice1945}, the equality between the transit-time-weighted Lagrangian shell average and the angularly averaged Eulerian energy holds in general:
\begin{equation}
\avg{e_{\mathrm{rel}}^{\lag}(\vect{x}_1, r)} = \frac{\sum_{\mathrm{cross}} e_{\mathrm{rel}}^{\lag}(t^*) \norm{\Delta v_\parallel^{\lag}(t^*)}^{-1}}{\sum_{\mathrm{cross}} \norm{\Delta v_\parallel^{\lag}(t^*)}^{-1}} = \frac{1}{4\pi} \int_{\mathbb{S}^2} \avg{\frac{1}{2} \norm{\Delta\vect{u}^{\eul}(t, \vect{x}_1, r\hat{\vect{n}})}^2} \dd\Omega = \avg{e_{\mathrm{rel}}^{\eul}(\vect{x}_1, r)}.
\label{eq:kac_rice_general}
\end{equation}
It is only when we further specialize Eq.~\eqref{eq:kac_rice_general} to the idealized **HIT benchmark** that statistical homogeneity eliminates the dependence on the base point $\vect{x}_1$ (allowing us to anchor the shell to any comoving particle $\vect{x}^+_1(t)$ by Galilean invariance) and $SO(3)$ isotropy renders the Eulerian integrand independent of $\hat{\vect{n}}$, collapsing the spherical integral to the purely scalar function of $r$:
\begin{equation}
\avg{e_{\mathrm{rel}}^{\lag}(r)} = \avg{e_{\mathrm{rel}}^{\eul}(r)} = {\cal G}(r)r^2.
\label{eq:kac_rice_energy}
\end{equation}
In HIT, incompressibility (von K\'arm\'an--Howarth relation) additionally ensures that the longitudinal and transverse $L^2$ components coincide across representations at all scales:
\bea
\begin{array}{l@{\hspace{+0.0cm}}l}
\ds \avg{(\Delta v_\parallel^{\lag})^2} = \avg{(\Delta u_\parallel^{\eul})^2} = D_{LL}(r), \\\\
\ds  \avg{\norm{\Delta\vect{v}_\perp^{\lag}}^2} = \avg{\norm{\Delta\vect{u}_\perp^{\eul}}^2} = 2D_{NN}(r) = 2D_{LL}(r) + r\frac{\partial D_{LL}(r)}{\partial r},
\end{array}
\eea

\begin{remark}[General Validity of Eq.~\eqref{eq:kac_rice_general} vs.\ Scalar Reduction in Eq.~\eqref{eq:kac_rice_energy}]
Equation~\eqref{eq:kac_rice_general} demonstrates that Kac--Rice transit-time weighting on spherical shells recovers the exact shell-averaged Eulerian relative kinetic energy in any stationary incompressible flow, regardless of anisotropy or inhomogeneity. However, in inhomogeneous or anisotropic turbulence (e.g., wall-bounded or shear flows), this shell average still depends on the base location $\vect{x}_1$ and discards directional information by integrating over $\mathbb{S}^2$. Only in the HIT benchmark does Eq.~\eqref{eq:kac_rice_general} reduce to the isotropic scalar identity Eq.~\eqref{eq:kac_rice_energy}, where the single function ${\cal G}(r)r^2$ completely characterizes the second-order relative kinematics at scale $r$.
\end{remark}

\begin{remark}[Why Transit-Time Weighting Preserves Only $p=2$ Moments]
Even when Eq.~\eqref{eq:kac_rice_general} or Eq.~\eqref{eq:kac_rice_energy} holds, one might ask why weighting shell crossings by $\norm{\Delta v_\parallel^{\lag}(t^*)}^{-1}$ does not equate statistical moments of \emph{any} order $p$. Statistically, the Kac--Rice weight cancels only the local geometric flux bias at the crossing instant $t^*$; it does not erase the cumulative Lagrangian history encoded in the orientation of the separation unit vector $\hat{\vect{n}}(t^*) = \Delta\vect{x}(t^*)/r$. Whereas in the Eulerian ensemble $\hat{\vect{n}}$ is statistically independent of the local velocity field, in Lagrangian dispersion $\hat{\vect{n}}(t^*)$ is dynamically correlated with the past history of the deformation gradient $\tens{L}(t^*)$ and preferentially aligned with extensional strain directions. 

In the Hilbert space $L^2$ ($p=2$), this alignment bias has no effect on the total relative kinetic energy: because the quadratic norm $\norm{\Delta\vect{v}_{\mathrm{rel}}^{\lag}}^2$ is induced by an inner product, Parseval's theorem guarantees that the unitary Koopman evolution preserves the $L^2$ norm regardless of how separation vectors rotate or align relative to the strain eigenvectors. Conversely, in non-Hilbertian Banach spaces $L^p$ ($p \neq 2$), norms are not invariant under unitary transformations: projecting onto the history-biased unit vector $\hat{\vect{n}}(t^*)$ breaks directional symmetry for odd orders ($p=1, 3$), while higher even powers ($p \ge 4$) amplify the non-Gaussian tails generated by cumulative stretching along material paths, causing $\avg{\norm{\Delta\vect{v}_{\mathrm{rel}}^{\lag}}^p}$ to depart from its Eulerian counterpart.
\end{remark}

\bigskip

\section{Application to Nondiffusive Closures of the von K\'arm\'an--Howarth and Corrsin Equations}
The Parseval-guaranteed invariance of the $L^2$ relative kinetic energy provides the exact kinematic link required to close the two-point correlation equations of homogeneous isotropic turbulence without introducing empirical eddy-viscosity parameters, as established in Ref. \cite{deDivitiis2026}.

Consider the longitudinal velocity increment $\Delta u_r = (\vect{u}(\vect{x}+\vect{r}) - \vect{u}(\vect{x})) \cdot \hat{\vect{r}}$ in the Eulerian frame and the radial separation rate $\dot{\xi}_\xi = \Delta\vect{v}_{\mathrm{rel}}^{\lag} \cdot \hat{\vect{n}} = \Lambda_{\mathrm{L}}(r) r$ in the Lagrangian frame, where $\Lambda_{\mathrm{L}}(r)$ is the instantaneous finite-scale Lyapunov exponent at scale $r = \norm{\Delta\vect{x}}$. By Parseval's $L^2$ invariance projected onto the longitudinal component along $\mathcal{S}_r$, the second-order moments coincide:
\begin{equation}
\avg{(\Delta u_r)^2}_{\eul} = \avg{\dot{\xi}_\xi^2}_{\lag} = \avg{\Lambda_{\mathrm{L}}^2(r)}_{\lag} r^2 = 2u^2\big(1 - f(r)\big),
\label{eq:longitudinal_parseval}
\end{equation}
where $u = \sqrt{\avg{\vect{u}\cdot\vect{u}}_{\eul}/3}$ is the root-mean-square velocity and $f(r) \equiv D_{N N}(r) = \avg{u_r u'_r}_{\eul}/u^2$ is the longitudinal velocity correlation function.

While the Eulerian longitudinal mean vanishes by homogeneity ($\avg{\Delta u_r}_{\eul} = 0$), the statistical distribution of the Lagrangian separation rate $\dot{\xi}_\xi$ and finite-scale Lyapunov exponent $\Lambda_{\mathrm{L}}(r)$ is governed by two distinct physical mechanisms~\cite{deDivitiis2026}:
\begin{enumerate}
\item \textbf{Asymmetry of the support interval:} Due to the intrinsic Lagrangian tendency of material separation and Lyapunov vectors to align with the local direction of maximum exponential growth (as in Oseledets--Ott alignment dynamics) coupled with local volume preservation, $\Lambda_{\mathrm{L}}(r)$ and $\dot{\xi}_\xi$ are distributed over an asymmetric interval $(-L/2, L)$ not centered at the origin.
\item \textbf{Uniformity of the probability density:} Because of spatial homogeneity and isotropy, no privileged positions or orientations exist in the flow. Consequently, the myriad Lagrangian realizations having an assigned separation scale $r$ but differing in spatial location and orientation are statistically indistinguishable (equiprobable), which directly yields a uniform probability density function over the asymmetric interval $(-L/2, L)$.
\end{enumerate}

Integrating over this asymmetric uniform probability density directly relates the first-order Lagrangian radial drift ($p=1$) to the square root of the second-order $L^2$ moment ($p=2$):
\begin{equation}
\avg{\dot{\xi}_\xi}_{\lag} = \avg{\Lambda_{\mathrm{L}}(r)}_{\lag} r = \frac{1}{2}\sqrt{\avg{\dot{\xi}_\xi^2}_{\lag}} = u\sqrt{\frac{1 - f(r)}{2}} > 0.
\label{eq:separation_speed}
\end{equation}
Finally, because the large Lagrangian bifurcation rate generates a finite spectral gap in the Liouville operator, the joint Eulerian--Lagrangian probability density factorizes exponentially fast ($F \to F_{\eul} F_{\lag}$)~\cite{deDivitiis2026}. Substituting this statistical decoupling together with Eq.~\eqref{eq:separation_speed} into the Liouville-integrated correlation equations yields parameter-free, nondiffusive closures for the triple-correlation cascade terms $K(r)$ (von K\'arm\'an--Howarth equation) and $G(r)$ (Corrsin equation):
\begin{equation}
\begin{aligned}
K(r) &= u^2 \frac{\partial f}{\partial r} \avg{\dot{\xi}_\xi}_{\lag} = u^3 \sqrt{\frac{1 - f}{2}} \frac{\partial f}{\partial r}, \\\\
G(r) &= \theta^2 \frac{\partial f_\theta}{\partial r} \avg{\dot{\xi}_\xi}_{\lag} = u\theta^2 \sqrt{\frac{1 - f}{2}} \frac{\partial f_\theta}{\partial r},
\end{aligned}
\end{equation}
where $\theta^2 = \avg{\vartheta^2}_{\eul}$ and $f_\theta(r) = \avg{\vartheta\vartheta'}_{\eul}/\theta^2$ is the passive-scalar correlation function. Thus, Parseval's $L^2$ energy invariance acts as the foundational bridge connecting two-point spatial correlations to the irreversible propagation of energy and scalar variance across scales.

\bigskip

\section{Dynamical Renormalization and Richardson's Dispersion Law}
\label{sec:Dynamical Renormalization}
A central physical insight of the present analysis is that Kolmogorov's inertial-range scaling law and Richardson's turbulent pair-dispersion law are two sides of the same coin: the former expresses the scale-local distribution of relative kinetic energy in the Eulerian frame, while the latter expresses its cumulative kinematic manifestation along separating trajectories in the Lagrangian frame. Crucially, the nondiffusive closures developed in Ref. \cite{deDivitiis2026} confirm this exact duality directly through the equality of Eulerian and Lagrangian mean relative kinetic energies guaranteed by Parseval's $L^2$ identity.

Constraining the Lagrangian $L^2$ energy to match the Eulerian energy profile $\avg{e_{\mathrm{rel}}^{\lag}(r)} = {\cal G}(r) r^2 \propto (\varepsilon r)^{2/3}$ imposes a strict dynamical bound on pair separation. In classical Oseledets--Lyapunov theory for smooth flows ($r \ll \eta$), $\tens{M}(t)$ is stationary and $\avg{\dot{\tens{L}}^{\mathsf{T}}\dot{\tens{L}}}$ grows exponentially at the maximum Lyapunov rate $\lambda_1 > 0$. In fully developed turbulence, however, Parseval matching with the inertial-range energy cascade forces the effective gradient operator $\tens{M}(t)$ to renormalize across scales as $\norm{\tens{M}(r)} \sim \varepsilon^{1/3}r^{-2/3}$.

This scale-dependent renormalization is directly consistent with the mean separation velocity derived in Eq.~\eqref{eq:separation_speed}. Specifically, substituting the Kolmogorov inertial-range form of the longitudinal correlation function,
\begin{equation}
1 - f(r) \simeq \frac{C_2}{2u^2}(\varepsilon r)^{2/3},
\label{Kolm_corr}
\end{equation}
into Eq.~\eqref{eq:separation_speed} eliminates the large-scale velocity $u$~\cite{deDivitiis2026} and yields
\begin{equation}
\frac{\dd r}{\dd t} \sim \avg{\dot{\xi}_\xi}_{\lag} = u\sqrt{\frac{1 - f(r)}{2}} \simeq \frac{\sqrt{C_2}}{2}\,\varepsilon^{1/3} r^{1/3},
\label{rdot}
\end{equation}
which recovers the Finite-Size Lyapunov Exponent scaling $\lambda(r) = \avg{\dot{\xi}_\xi}_{\lag}/r \sim \varepsilon^{1/3}r^{-2/3}$.

Taking into account that the instantaneous separation rate $\dd r/\dd t$ fluctuates over an asymmetric interval of the form $(-\hat{L}/2, \hat{L})$, Eq.~\eqref{rdot} allows $\dd r/\dd t$ to be expressed in stochastic form as
\begin{equation}
\frac{\dd r}{\dd t} = u\sqrt{\frac{1 - f(r)}{2}}\,\omega \simeq \frac{\sqrt{C_2}}{2}\,\varepsilon^{1/3} r^{1/3} \omega,
\end{equation}
where $\omega \in (-\hat{L}/2, \hat{L})$ is a dimensionless stochastic variable uniformly distributed over its asymmetric support interval and normalized such that
\begin{equation}
\avg{\omega}_{\hat{L}} = 1
\end{equation}
(which fixes $\hat{L} = 4$, i.e., $\omega \in (-2, 4)$). Integrating this stochastic differential equation over the inertial range ($t \gg (r_0^2/\varepsilon)^{1/3}$) directly yields Richardson's $t^3$ pair-dispersion law:
\begin{equation}
\avg{r^2(t)} = g\,\varepsilon\,t^3,
\end{equation}
where $g$ is the universal Richardson constant. Accounting for the asymmetric uniform distribution of $\omega$, the present analysis yields an explicit analytical expression for $g$ directly in terms of the Kolmogorov velocity-correlation constant $C_2$:
\begin{equation}
g = \frac{C_2^{3/2}}{27} \avg{\omega^3}_{\hat{L}} = \frac{10}{27}\,C_2^{3/2}.
\label{eq:richardson_constant}
\end{equation}

Notably, Eq.~\eqref{eq:richardson_constant} agrees closely with the current turbulence literature in both its functional scaling and its quantitative prediction. From a dimensional and functional standpoint, the scaling $g \propto C_2^{3/2}$ is consistent with Lagrangian stochastic models and closure analyses linking relative dispersion to the second-order Eulerian structure function~\cite{SalazarCollins2009, Thomson1990, Sawford2001}. Quantitatively, substituting the established empirical and DNS range of the longitudinal Kolmogorov constant, $C_2 \approx 2.0\text{--}2.13$~\cite{Sreenivasan1995, YeungZhou1997}, into Eq.~\eqref{eq:richardson_constant} yields $g \approx 1.05\text{--}1.15$, which falls squarely within the consensus range ($g \approx 0.5\text{--}1.2$) reported across high-Reynolds-number direct numerical simulations, laboratory particle-tracking experiments, and atmospheric observations~\cite{OttMann2000, BoffettaSokolov2002, Bourgoin2006, SalazarCollins2009, Yeung2002}. Furthermore, within the nondiffusive closure framework of the von K\'arm\'an--Howarth equation developed in Ref. \cite{deDivitiis2026}, the asymptotic inertial-range solution directly predicts the analytical value $C_2 = 4^{2/3} \approx 2.52$ in the Kolmogorov subrange; inserting this theoretical estimate into Eq.~\eqref{eq:richardson_constant} yields the closed-form value $g = \frac{40}{27} \approx 1.48$. It should be emphasized that both $C_2 = 4^{2/3}$ and $g = \frac{40}{27}$ represent \textbf{asymptotic values} strictly attained in the infinite-Reynolds-number limit ($R_\lambda \to \infty$) within an ideal inertial subrange; in actual time-dependent or finite-Reynolds-number solutions of the closed von K\'arm\'an--Howarth equation, the effective values extracted across the scaling range can depart from these asymptotic limits depending on the specific initial conditions and the Taylor-scale Reynolds number $R_\lambda$~\cite{deDivitiis2026, deDivitiis2026_a}.

Thus, Eq.~\eqref{rdot} confirms that Kolmogorov's inertial-range scaling law and Richardson's $t^3$ pair-dispersion law are indeed two facets of a single underlying kinematic reality: by equating the Eulerian and Lagrangian mean relative kinetic energies via Parseval's $L^2$ identity, the nondiffusive closure of the von K\'arm\'an--Howarth equation proposed in \cite{deDivitiis2026} simultaneously closes the two-point spatial correlations and determines the Richardson constant analytically as a function of the Kolmogorov constant.

\bigskip
 
\section{Symmetry Breaking for Non-Hilbertian Moments (\texorpdfstring{$p \neq 2$}{p != 2})}
Because the equivalence between Eulerian and Lagrangian descriptions stems from Parseval's identity on $L^2$, it applies exclusively to quadratic ($p=2$) observables. For $p \neq 2$, the statistical moments correspond to norms in $L^p$ Banach spaces, which lack inner-product invariance under the Koopman flow operator $U_t$:

\begin{table}[h!]
\centering
\small
\caption{Comparison of $L^2$ (Parseval-invariant) and $L^p$ ($p \neq 2$, non-invariant) moments between Eulerian and Lagrangian representations in HIT.}
\label{tab:moments_comparison}
\begin{tabularx}{\textwidth}{@{} l >{\raggedright\arraybackslash}X >{\raggedright\arraybackslash}X >{\raggedright\arraybackslash}X @{}}
\toprule
\textbf{Order ($p$)} & \textbf{Functional / Physical Role} & \textbf{Eulerian ($\Delta\bm{u}^{\mathrm{E}}$)} & \textbf{Lagrangian ($\Delta\bm{v}_{\mathrm{rel}}^{\mathrm{L}}$)} \\ \midrule
$p = 1$ (radial) & $L^1$ projection / Mean drift & $\langle \Delta u_\parallel^{\mathrm{E}} \rangle = 0$ (homogeneity) & $\langle \Delta v_\parallel^{\mathrm{L}} \rangle = \mathrm{d}\langle r \rangle/\mathrm{d}t > 0$ (dispersion) \\ \addlinespace
$p = 2$ & \textbf{$L^2$ Hilbert norm / Kinetic energy} & $\langle \lvert \Delta\bm{u}^{\mathrm{E}} \rvert^2 \rangle = 2{\cal G}(r)r^2$ & $\langle \lvert \Delta\bm{v}_{\mathrm{rel}}^{\mathrm{L}} \rvert^2 \rangle = 2{\cal G}(r)r^2$ (\textbf{Parseval invariant}) \\ \addlinespace
$p = 3$ (radial) & $L^3$ skewness / Cascade arrow & $S_3^{\mathrm{E}}(r) = -\frac{4}{5}\varepsilon r < 0$ & Positive dominance ($\Delta v_\parallel^{\mathrm{L}} > 0$ alignment) \\ \addlinespace
$p \ge 4$ & $L^p$ flatness / Intermittency & Scaling $\propto r^{\zeta_p^{\mathrm{E}}}$ & Distinct anomalous scaling ($\zeta_p^{\mathrm{L}} \neq \zeta_p^{\mathrm{E}}$) \\ \bottomrule
\end{tabularx}
\end{table}

\begin{itemize}
\item \textbf{First-Order Radial Drift ($p = 1$):} In the Eulerian frame, $\hat{\vect{n}} = \vect{r}/r$ is deterministic and $\avg{\Delta u_\parallel^{\eul}} = 0$. In the Lagrangian frame, $\hat{\vect{n}}(t) = \Delta\vect{x}(t)/r(t)$ aligns dynamically with the extensional eigenvectors of the strain-rate tensor $\tens{S}(t)$, generating irreversible pair separation: $\avg{\Delta v_\parallel^{\lag}(t)} = \dd\avg{r(t)}/\dd t > 0$.
\item \textbf{Third-Order Asymmetry ($p = 3$):} Kolmogorov's $4/5$-law gives $S_3^{\eul}(r) = \avg{(\Delta u_\parallel^{\eul})^3} = -\frac{4}{5}\varepsilon r < 0$, reflecting compressional vortex-stretching events. In Lagrangian dispersion, fluid pairs escape compressional zones and spend more time in extensional regions, biasing radial velocities toward $\Delta v_\parallel^{\lag} > 0$ and reversing the sign of odd-order skewness.
\item \textbf{Higher-Order Intermittency ($p \ge 4$):} Because $L^p$ spaces for $p \ge 4$ are non-Hilbertian, unitary flow evolution does not preserve $p$-th order moments. Extremal eigenvalues of $\tens{L}(t)$ and rare intense vortical structures are weighted differently along material paths than in uniform spatial averages, producing distinct intermittency exponents ($\zeta_p^{\lag} \neq \zeta_p^{\eul}$).
\end{itemize}

\bigskip

\section{Stationary Forced von K\'arm\'an--Howarth Formulation and Numerical Integration}
\label{sec:forced_kh}

To investigate the Parseval-based relation between Eulerian two-point correlations and Lagrangian relative dispersion at finite Taylor-scale Reynolds numbers $R_\lambda$, we compute statistically stationary solutions of the forced von K\'arm\'an--Howarth equation closed via  nondiffusive formulation~\cite{deDivitiis2026, deDivitiis2026_a}.

In homogeneous and isotropic turbulence sustained by large-scale external forcing, the evolution of the longitudinal velocity correlation function $f(t, r) \equiv D_{NN}(t, r) = \avg{u_r u'_r}_{\eul}/u^2(t)$ is governed by the forced von K\'arm\'an--Howarth equation~\cite{KarmanHowarth1938, deDivitiis2026}:
\begin{equation}
\frac{\partial \big(u^2 f\big)}{\partial t} = K(t, r) + 2\nu u^2 \left(\frac{\partial^2 f}{\partial r^2} + \frac{4}{r}\frac{\partial f}{\partial r}\right) + F_{\mathrm{forc}}(t, r),
\label{eq:forced_kh}
\end{equation}
or, equivalently, in normalized form for $f(t, r)$,
\begin{equation}
\frac{\partial f}{\partial t} = \frac{K(t, r)}{u^2} + 2\nu \left(\frac{\partial^2 f}{\partial r^2} + \frac{4}{r}\frac{\partial f}{\partial r}\right) - \frac{f}{u^2}\frac{\dd u^2}{\dd t} + \frac{F_{\mathrm{forc}}(t, r)}{u^2},
\label{eq:forced_kh_norm}
\end{equation}
where $\nu$ is the kinematic viscosity, $F_{\mathrm{forc}}(t, r)$ represents the two-point correlation of the external large-scale forcing, and $K(t, r)$ is the triple-correlation energy-cascade term defined in terms of the longitudinal triple velocity correlation $k(t, r) = \avg{u_r^2 u'_r}_{\eul}/u^3$ by~\cite{KarmanHowarth1938, deDivitiis2026}
\begin{equation}
K(t, r) = u^3 \left(\frac{\partial}{\partial r} + \frac{4}{r}\right) k(t, r).
\label{eq:K_definition}
\end{equation}
Substituting the parameter-free, nondiffusive closure derived in Section~5 (Eq.~\eqref{eq:separation_speed})~\cite{deDivitiis2026},
\begin{equation}
K(t, r) = u^2 \frac{\partial f(t, r)}{\partial r} \avg{\dot{\xi}_\xi}_{\lag} = u^3 \sqrt{\frac{1 - f(t, r)}{2}}\,\frac{\partial f(t, r)}{\partial r},
\label{eq:kh_closure_forced}
\end{equation}
into Eq.~\eqref{eq:forced_kh} yields a closed nonlinear partial differential equation for $u^2(t)f(t, r)$:
\begin{equation}
\frac{\partial \big(u^2 f\big)}{\partial t} = u^3 \sqrt{\frac{1 - f}{2}}\,\frac{\partial f}{\partial r} + 2\nu u^2 \left(\frac{\partial^2 f}{\partial r^2} + \frac{4}{r}\frac{\partial f}{\partial r}\right) + F_{\mathrm{forc}}(t, r).
\label{eq:closed_forced_kh}
\end{equation}
Notice that, because $K(t, r)$ depends only on the first spatial derivative $\partial f/\partial r$ rather than on second-order diffusive terms, Eq.~\eqref{eq:closed_forced_kh} describes the inter-scale energy cascade as a nondiffusive wave-like propagation of correlations along $r$ with effective propagation speed $\avg{\dot{\xi}_\xi}_{\lag} = u\sqrt{(1-f)/2}$~\cite{deDivitiis2026}.

In the limit $r \to 0$, regularity and isotropy require $f(t, 0) = 1$, $\partial f/\partial r|_{r=0} = 0$, and $K(t, r) = \mathcal{O}(r^2)$ (since $1 - f(t, r) \simeq \frac{1}{2}(r/\lambda_T)^2$), so that evaluating Eq.~\eqref{eq:closed_forced_kh} at $r = 0$ recovers the global turbulent kinetic energy balance:
\begin{equation}
\frac{\dd u^2}{\dd t} = 10\nu u^2 \left.\frac{\partial^2 f}{\partial r^2}\right|_{r=0} + F_{\mathrm{forc}}(t, 0) = -\frac{10\nu u^2}{\lambda_T^2(t)} + F_{\mathrm{forc}}(t, 0) = -\frac{2}{3}\varepsilon(t) + F_{\mathrm{forc}}(t, 0),
\label{eq:tke_balance}
\end{equation}
where $\lambda_T(t) \equiv \big(-f''(t, 0)\big)^{-1/2}$ is the transverse Taylor microscale and $\varepsilon(t) = 15\nu u^2(t)/\lambda_T^2(t)$ is the mean energy dissipation rate.

To inject energy exclusively at the largest scales without contaminating the inertial or dissipative dynamics, the forcing correlation $F_{\mathrm{forc}}(t, r)$ is prescribed with a Gaussian spatial profile:
\begin{equation}
F_{\mathrm{forc}}(t, r) = \frac{2}{3}\varepsilon_0(t) \exp\!\left( -\frac{r^2}{2\lambda_F^2} \right),
\qquad
\varepsilon_0(t) = \frac{15\nu u_{\mathrm{forc}}^2}{\lambda_T^2(t)},
\label{eq:gaussian_forcing}
\end{equation}
where $\lambda_F$ is the characteristic forcing length scale and the reference forcing velocity variance is set equal to its initial value, $u_{\mathrm{forc}}^2 = u^2(0)$. Substituting $F_{\mathrm{forc}}(t, 0) = \frac{2}{3}\varepsilon_0(t) = 10\nu u_{\mathrm{forc}}^2/\lambda_T^2(t)$ into Eq.~\eqref{eq:tke_balance} gives
\begin{equation}
\frac{\dd u^2}{\dd t} = -\frac{10\nu}{\lambda_T^2(t)}\big(u^2(t) - u_{\mathrm{forc}}^2\big),
\label{eq:tke_constant_u}
\end{equation}
which vanishes identically at all times when initialized with $u^2(0) = u_{\mathrm{forc}}^2$. Consequently, the root-mean-square velocity $u(t) \equiv u(0) = u_{\mathrm{forc}}$ remains strictly constant throughout the simulation, whereas the Taylor microscale $\lambda_T(t)$ (and hence $\varepsilon(t)$ and $R_\lambda(t) = u\lambda_T(t)/\nu$) evolves dynamically during the transient until reaching its stationary value. Crucially, $\lambda_F$ is chosen to be greater than or equal to the longitudinal integral length scale $L_{\mathrm{int}} = \int_0^\infty f(r)\,\dd r$ ($\lambda_F \ge L_{\mathrm{int}}$), ensuring that energy injection remains confined to low wavenumbers and that an unforced inertial cascade develops across intermediate scales $r \ll L_{\mathrm{int}}$. Substituting Eqs.~\eqref{eq:gaussian_forcing} and \eqref{eq:tke_constant_u} (with $\dd u^2/\dd t = 0$) into Eq.~\eqref{eq:forced_kh_norm} yields the explicit evolution equation for $f(t, r)$:
\begin{equation}
\frac{\partial f}{\partial t} = u\sqrt{\frac{1 - f}{2}}\,\frac{\partial f}{\partial r} + 2\nu \left(\frac{\partial^2 f}{\partial r^2} + \frac{4}{r}\frac{\partial f}{\partial r}\right) + \frac{10\nu}{\lambda_T^2(t)}\exp\!\left( -\frac{r^2}{2\lambda_F^2} \right).
\label{eq:explicit_f_evolution}
\end{equation}

\bigskip

\subsection{Numerical Discretization and Convergence to Stationarity}
Equation~\eqref{eq:explicit_f_evolution} is discretized on a spatial domain $r \in [0, r_{\max}]$ (with $r_{\max} \gg \lambda_F$) using high-order finite differences on a stretched grid that accurately resolves both the dissipative subrange ($r \lesssim \eta = (\nu^3/\varepsilon)^{1/4}$) and the large-scale decay of $f(t, r)$, subject to the boundary conditions $\partial f/\partial r|_{r=0} = 0$ and $f(t, r_{\max}) = 0$.

Starting from an assigned initial correlation profile $f(0, r) = f_0(r)$ with fixed velocity scale $u = u_{\mathrm{forc}}$, the semi-discrete system is integrated forward in time using an explicit fourth-order Runge--Kutta (RK4) scheme equipped with adaptive time-step control. At each step, the time increment $\Delta t$ is dynamically adjusted to satisfy local truncation-error tolerances as well as both the viscous diffusive stability limit (governed by $2\nu$) and the convective Courant--Friedrichs--Lewy (CFL) condition associated with the scale-dependent propagation speed $u\sqrt{(1-f)/2}$.

The integration is carried through the initial transient until $\lambda_T(t)$ and $f(t, r)$ settle onto a statistically stationary state ($\varepsilon(t) = \varepsilon_0(t) \to \varepsilon_{\mathrm{stat}}$). Stationarity is rigorously verified by requiring that the temporal rates of change of $\lambda_T(t)$, $\varepsilon(t)$, and all scale-by-scale observables vanish within numerical precision:
\begin{equation}
\left\lvert \frac{1}{\lambda_T}\frac{\dd \lambda_T}{\dd t} \right\rvert \to 0, \qquad
\left\lvert \frac{1}{\varepsilon}\frac{\dd \varepsilon}{\dd t} \right\rvert \to 0, \qquad
\max_{r}\left\lvert \frac{\partial f(t, r)}{\partial t} \right\rvert \to 0, \qquad
\max_{k}\left\lvert \frac{\partial E(t, k)}{\partial t} \right\rvert \to 0,
\label{eq:stationarity_criteria}
\end{equation}
where the three-dimensional energy spectrum $E(t, k)$ is computed from the longitudinal correlation $f(t, r)$ via the inverse Fourier--Bessel transform~\cite{Batchelor1953, MoninYaglom1975}:
\begin{equation}
E(t, k) = \frac{u^2}{\pi} \int_0^\infty f(t, r)\,k r \big( \sin(kr) - kr\cos(kr) \big)\,\dd r.
\label{eq:energy_spectrum}
\end{equation}
The converged stationary profile $f(r) \equiv D_{NN}(r)$ and its associated stationary parameters ($u$, $\varepsilon$, $\lambda_T$, and $R_\lambda = u\lambda_T/\nu$) then serve as the exact Eulerian input for determining Lagrangian relative dispersion in Section~\ref{sec:richardson_identification}.

\bigskip

\section{Mathematical Formulation for Identifying the Richardson Constant and Scaling Exponent}
\label{sec:richardson_identification}

Once the stationary longitudinal velocity correlation $f(r) \equiv D_{NN}(r)$ is obtained from Eq.~\eqref{eq:explicit_f_evolution} at a given finite Taylor-scale Reynolds number $R_\lambda$, the corresponding Lagrangian pair-dispersion statistics follow directly from the stochastic separation equation derived in Section~6:
\begin{equation}
\frac{\dd r}{\dd t} = u\sqrt{\frac{1 - f(r)}{2}}\,\omega, \qquad r(0) = r_0,
\label{eq:sde_separation}
\end{equation}
where $r_0$ is the initial pair separation and $\omega \in (-2, 4)$ is the dimensionless stochastic parameter uniformly distributed with probability density
\begin{equation}
p_\Omega(\omega) = \begin{cases}
\dfrac{1}{6}, & \omega \in (-2, 4), \\[6pt]
0, & \text{otherwise},
\end{cases}
\qquad \text{such that } \avg{\omega}_{\hat{L}} = \int_{-2}^{4} \omega\,p_\Omega(\omega)\,\dd\omega = 1.
\label{eq:omega_pdf}
\end{equation}

\bigskip

\subsection{Separation of Variables and Formal Inversion}
Because $f(r)$ is stationary and $u$ is constant in the statistically steady state, Eq.~\eqref{eq:sde_separation} is separable for each realization of $\omega$. Defining the cumulative kinematic transit function $\Psi(r)$ as
\begin{equation}
\Psi(r) = \int_{r_0}^{r} \frac{\dd\rho}{\sqrt{\big(1 - f(\rho)\big)/2}},
\label{eq:psi_integral}
\end{equation}
integrating Eq.~\eqref{eq:sde_separation} from $t = 0$ to $t$ yields the implicit trajectory relation
\begin{equation}
\Psi\big(r(t, \omega)\big) = u\,\omega\,t.
\label{eq:implicit_trajectory}
\end{equation}
Since $1 - f(\rho) > 0$ for all $\rho > 0$, the integrand in Eq.~\eqref{eq:psi_integral} is strictly positive and $\Psi(r)$ is strictly monotonically increasing, guaranteeing a unique inverse map $\Psi^{-1}$. By formal inversion of Eq.~\eqref{eq:implicit_trajectory}, the instantaneous pair separation conditioned on $\omega$ is given by
\begin{equation}
r(t, \omega) = \begin{cases}
\Psi^{-1}(u\,\omega\,t), & \text{if } u\,\omega\,t > \Psi(0), \\[4pt]
0, & \text{if } u\,\omega\,t \le \Psi(0),
\end{cases}
\label{eq:formal_inversion}
\end{equation}
where the lower branch accounts for contracting realizations ($\omega < 0$) that reach zero separation ($r = 0$, a fixed point of Eq.~\eqref{eq:sde_separation} since $1 - f(0) = 0$) in finite time. Numerically, $\Psi(r)$ is evaluated by high-precision quadrature of the converged stationary profile $f(r)$, and $r(t, \omega)$ is determined across a dense discretization of $\omega \in (-2, 4)$ via monotonic spline/root-finding inversion.

Averaging $[r(t, \omega)]^2$ over the uniform probability density $p_\Omega(\omega)$ in Eq.~\eqref{eq:omega_pdf} yields the mean-square pair separation as a function of time:
\begin{equation}
\avg{r^2(t)} = \int_{-2}^{4} \big[r(t, \omega)\big]^2 p_\Omega(\omega)\,\dd\omega = \frac{1}{6} \int_{-2}^{4} \big[r(t, \omega)\big]^2\,\dd\omega.
\label{eq:msd_integral}
\end{equation}

\bigskip

\subsection{Diagnostic Identification of the Inertial-Range Plateau}
To extract the finite-$R_\lambda$ Richardson constant and the temporal scaling exponent objectively without subjective curve-fitting bias, we define the instantaneous logarithmic scaling exponent $m(t)$ and the compensated Richardson function $g_{\mathrm{eff}}(t)$:
\begin{equation}
m(t) = \frac{\dd \ln \avg{r^2(t)}}{\dd \ln t} = \frac{t}{\avg{r^2(t)}}\frac{\dd \avg{r^2(t)}}{\dd t}, \qquad
g_{\mathrm{eff}}(t) = \frac{\avg{r^2(t)}}{\varepsilon\,t^3}.
\label{eq:plateau_diagnostics}
\end{equation}
Within the inertial subrange time window $\tau_\eta \ll t \ll T_L$ (where $\tau_\eta = (\nu/\varepsilon)^{1/2}$ is the Kolmogorov timescale and $T_L = L_{\mathrm{int}}/u$ is the integral timescale), relative dispersion enters the Richardson scaling regime where both diagnostics simultaneously exhibit an extended plateau:
\begin{equation}
m(t) \simeq 3, \qquad g_{\mathrm{eff}}(t) \simeq g(R_\lambda) = \text{const}.
\label{eq:plateau_condition}
\end{equation}

In the idealized infinite-$R_\lambda$ limit ($1 - f(r) = \frac{C_2}{2u^2}(\varepsilon r)^{2/3}$ with $C_2 = 4^{2/3}$), Eq.~\eqref{eq:psi_integral} integrates analytically to $\Psi(r) = \frac{3u}{\sqrt{C_2}\varepsilon^{1/3}}\big(r^{2/3} - r_0^{2/3}\big)$, whose inversion for $r_0 \to 0$ and integration over $p_\Omega(\omega)$ in Eq.~\eqref{eq:msd_integral} yields an exact plateau with $m(t) = 3$ and
\begin{equation}
g_{\mathrm{eff}}(t) = \frac{C_2^{3/2}}{27} \int_{-2}^{4} \omega^3\,p_\Omega(\omega)\,\dd\omega = \frac{C_2^{3/2}}{27}\avg{\omega^3}_{\hat{L}} = \frac{10}{27}\,C_2^{3/2} = \frac{40}{27} \approx 1.4815,
\label{eq:benchmark_verification}
\end{equation}
providing an exact analytical benchmark for the numerical procedure at finite Reynolds numbers.

\bigskip

\section{Results and Discussion}
\label{sec:results_discussion}

In this section, we present numerical results that jointly confirm Kolmogorov's inertial-range scaling and Richardson's $t^3$ pair-dispersion law as two complementary manifestations of the same underlying $L^2$ invariance. To this end, the closed forced von K\'arm\'an--Howarth equation (Eq.~\eqref{eq:explicit_f_evolution}) is integrated in time starting from a prescribed Loitsiansky initial longitudinal correlation profile:
\bea
\begin{array}{l@{\hspace{+0.0cm}}l}
\ds f(0, r) = \left( 1 + \frac{1}{5} \frac{r^2}{\lambda_T^2(0)} \right)^{-5/2} \approx \frac{1}{r^5}.
\end{array}
\label{L}
\eea
All numerical runs share the exact same initial conditions for the root-mean-square velocity, the transverse Taylor microscale, and the initial Taylor-scale Reynolds number:
\bea
\begin{array}{l@{\hspace{+0.0cm}}l}
\ds u^2(0) = 1, \qquad \lambda_T(0) = 1, \qquad R_\lambda(0) = 2000.
\end{array}
\eea
Six distinct simulations are performed by varying the dimensionless large-scale forcing length scale across $\lambda_F/\lambda_T(0) = 1, 5, 10, 15, 20, 25$. By construction of the forcing amplitude $\varepsilon_0(t)$ in Eq.~\eqref{eq:gaussian_forcing}, the velocity standard deviation $u(t) = u(0) = 1$ remains strictly constant throughout the entire integration, whereas $\lambda_T(t)$ and $R_\lambda(t)$ evolve dynamically until settling onto distinct statistically stationary states determined by $\lambda_F/\lambda_T(0)$.

\bigskip

\subsection{Transient Evolution and Stationary Eulerian Statistics}
\begin{figure}[h!]
	\centering
	\includegraphics[width=170mm,height=70mm]{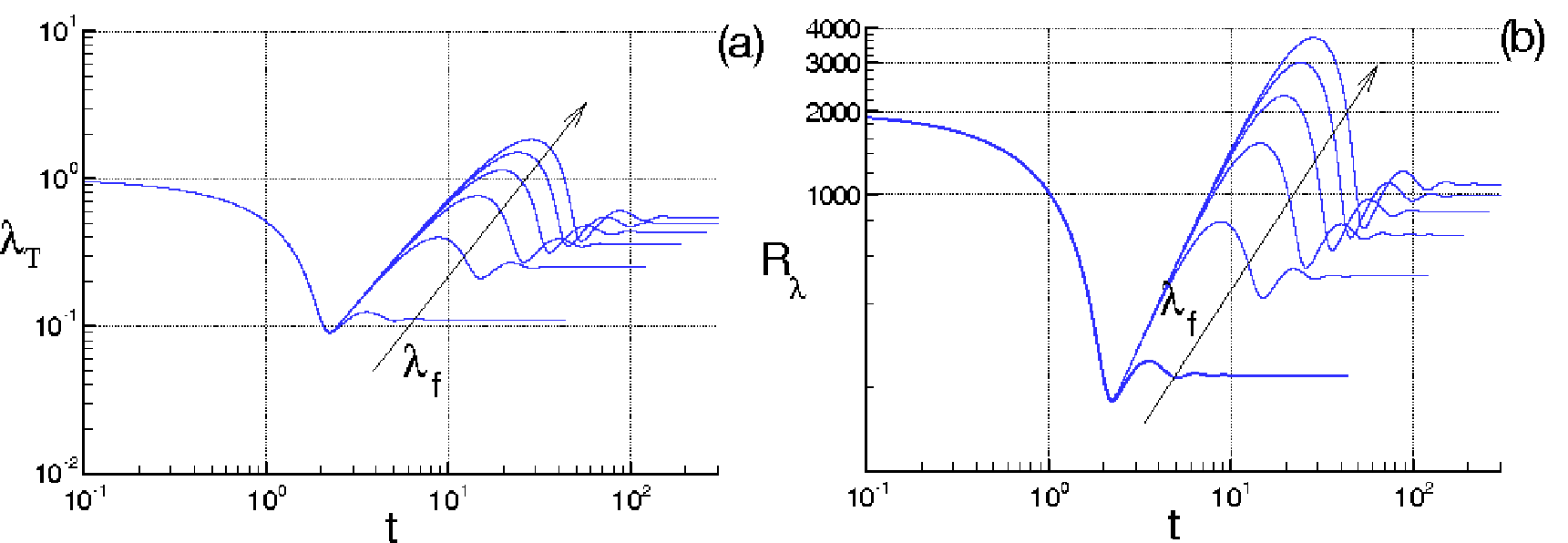}
\caption{Temporal evolution from the common initial state ($R_\lambda(0)=2000$, $\lambda_T(0)=1$) of (a) the Taylor microscale $\lambda_T(t)$ and (b) the Taylor-scale Reynolds number $R_\lambda(t)$ versus dimensionless time $t\,u(0)/\lambda_T(0)$ for forcing length scales $\lambda_F/\lambda_T(0) = 1, 5, 10, 15, 20, 25$, converging to the stationary states $R_\lambda = 221, 506, 716, 868, 990, 1088$, respectively.}
\label{figura_1}
\end{figure}

Figure~\ref{figura_1} displays the temporal evolution of the Taylor microscale $\lambda_T(t)$ and the Taylor-scale Reynolds number $R_\lambda(t)$ as functions of the dimensionless time $t$ measured in units of the initial Lyapunov timescale $1/\Lambda(0) = \lambda_T(0)/u(0)$. Consistent with previous observations in decaying homogeneous isotropic turbulence~\cite{deDivitiis2026_a}, each simulation exhibits an initial developmental stage lasting approximately two initial Lyapunov times ($0 \le t \lesssim 2$), during which both $\lambda_T$ and $R_\lambda$ decrease nearly linearly with time. For $t > 2$, the large-scale forcing arrests this decay and drives $\lambda_T(t)$ and $R_\lambda(t)$ through a relaxation transient toward a statistically stationary regime where both the two-point velocity correlations and the corresponding energy spectra become fully developed and time-independent.

\begin{figure}[h!]
	\centering
	\includegraphics[width=170mm,height=150mm]{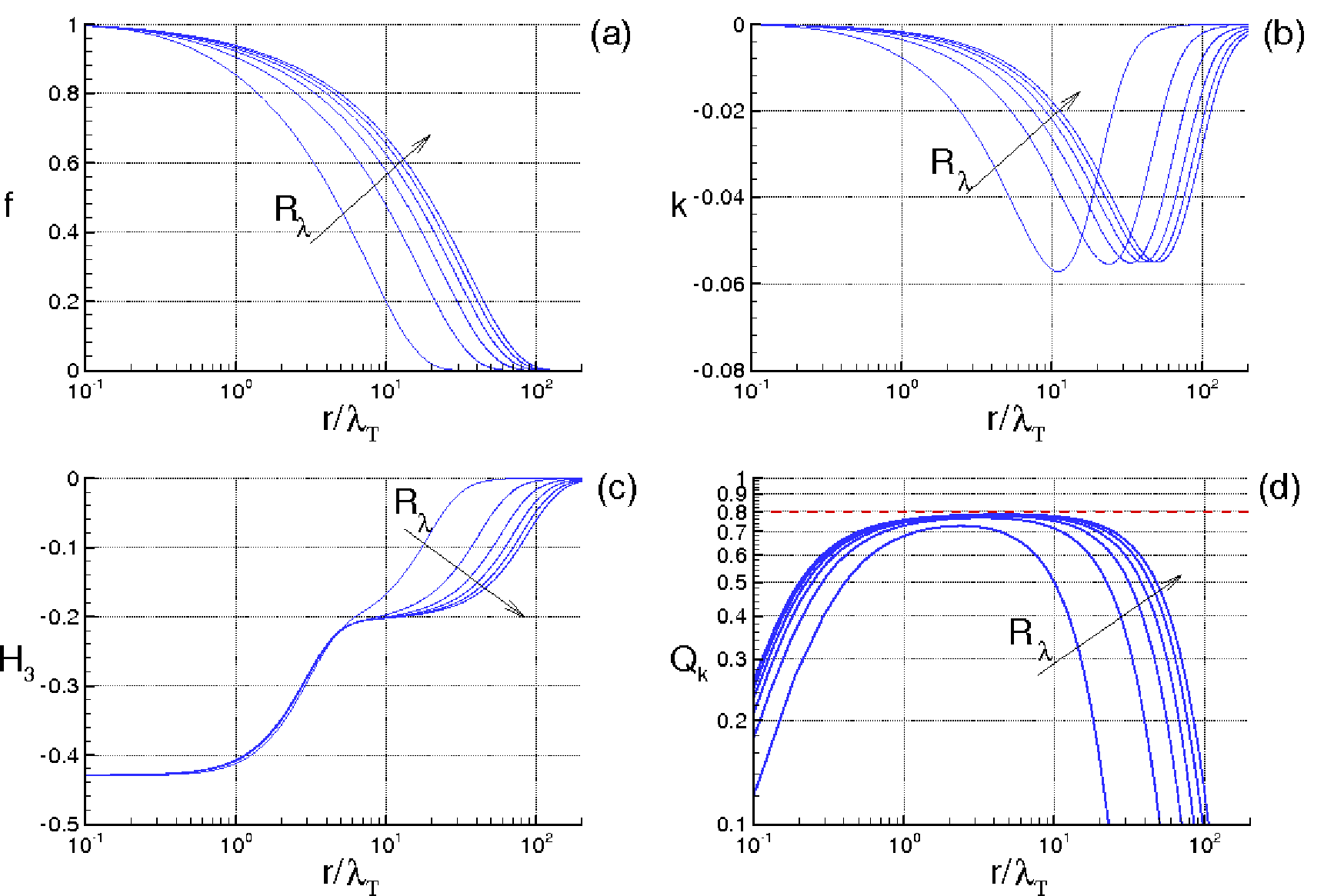}
\caption{Converged stationary Eulerian profiles versus radial separation $r$ for the final stationary Reynolds numbers $R_\lambda = 221, 506, 716, 868, 990, 1088$ (corresponding to $\lambda_F/\lambda_T(0) = 1, 5, 10, 15, 20, 25$): (a) longitudinal double correlation $f(r)$, (b) longitudinal triple correlation $k(r)$, (c) longitudinal velocity-increment skewness $H_3(r)$, and (d) spatial Kolmogorov function $Q_k(r)$ compared with the theoretical $4/5$ limit (red dashed line).}
\label{figura_2}
\end{figure}

\begin{figure}[h!]
	\centering
	\includegraphics[width=160mm,height=80mm]{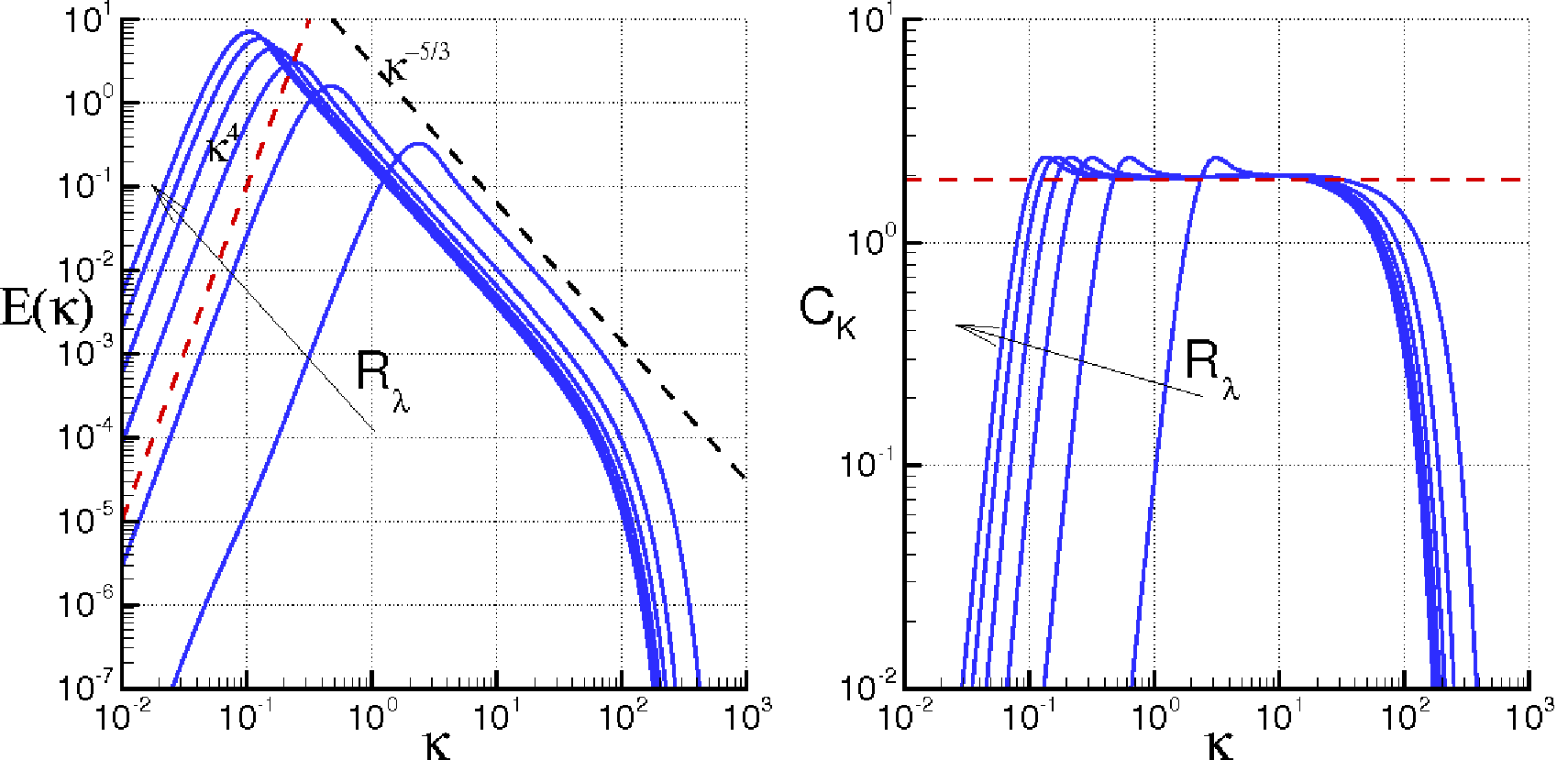}
\caption{(a) Stationary three-dimensional kinetic energy spectra $E(k)$ compared with $k^{-5/3}$ (black dashed) and $k^4$ (red dashed) power laws, and (b) compensated energy spectra $\hat{C}_K(k)$ compared with the theoretical constant $C_K \approx 1.916$ (dashed line) for the final stationary states $R_\lambda = 221, 506, 716, 868, 990, 1088$.}
\label{figura_3}
\end{figure}

Once the initial transient has completely subsided, the six forcing scales $\lambda_F/\lambda_T(0) = $ $1$, $5$, $10$, $15$, $20$, $25$ converge to the stationary Taylor microscales
\[
\lambda_T = 0.110426, \; 0.252979, \; 0.357464, \; 0.434256, \; 0.494987, \; 0.544204,
\]
respectively, which correspond to the final stationary Taylor-scale Reynolds numbers
\[
R_\lambda \simeq 221, \; 506, \; 716, \; 868, \; 990, \; 1088,
\]
respectively.
For each of these six converged stationary states, Fig.~\ref{figura_2} illustrates the radial profiles of the longitudinal double velocity correlation $f(r)$ (Fig.~\ref{figura_2}a), the longitudinal triple velocity correlation $k(r)$ (Fig.~\ref{figura_2}b), the longitudinal velocity-increment skewness $H_3(r)$ (Fig.~\ref{figura_2}c),
\bea
\ds H_3(r) = \frac{\avg{(\Delta u_r)^3}_{\eul}}{\avg{(\Delta u_r)^2}_{\eul}^{3/2}},
\eea
and the spatial Kolmogorov function $Q_k(r)$ (Fig.~\ref{figura_2}d),
\bea
\ds Q_k(r) = -\frac{\avg{(\Delta u_r)^3}_{\eul}}{r\,\varepsilon}.
\eea
Across all stationary regimes, the peak magnitude of the triple correlation reaches $\lvert k \rvert \approx 0.055$, in close agreement with standard turbulence benchmarks~\cite{Pope2000} and comparable to values reported for decaying HIT~\cite{deDivitiis2026_a}. The skewness $H_3(r)$ displays a characteristic sigmoidal profile bridging two distinct plateaus: in the dissipative limit ($r \to 0$), all curves converge to $H_3(0) = -3/7$, whereas in the inertial subrange they approach the theoretical plateau $H_3(r) \simeq \frac{4}{5} C_2^{-3/2} = 0.20$ predicted by the nondiffusive closure value $C_2 = 4^{2/3}$~\cite{deDivitiis2026}. As expected physically, a well-defined inertial plateau in $H_3(r)$ emerges only at sufficiently high stationary Reynolds numbers ($R_\lambda \gtrsim 500\text{--}1000$); at lower or moderate $R_\lambda$, the separation of scales is too narrow to sustain a flat plateau, and $H_3(r)$ exhibits only an oblique inflection point before relaxing toward zero at large separations. Correspondingly, the spatial Kolmogorov function $Q_k(r)$ develops an inertial plateau whose width broadens monotonically with $R_\lambda$ and progressively approaches the theoretical $4/5$ law (red dashed horizontal line in Fig.~\ref{figura_2}d).
Figure~\ref{figura_3}a presents the stationary three-dimensional turbulent kinetic energy spectra $E(k)$ computed via Eq.~\eqref{eq:energy_spectrum} for the same six converged states, alongside the $k^{-5/3}$ inertial-range scaling (black dashed line) and the $k^4$ large-scale Batchelor--Loitsiansky asymptote (red dashed line). Every stationary spectrum follows the $k^{-5/3}$ scaling over an inertial wavenumber range that widens steadily as $R_\lambda$ increases. Figure~\ref{figura_3}b shows the corresponding compensated energy spectra,
\bea
\begin{array}{l@{\hspace{+0.0cm}}l}
\ds \hat{C}_K(k) = \frac{E(k)\,k^{5/3}}{\varepsilon^{2/3}},
\end{array}
\eea
where the horizontal dashed line marks the theoretical Kolmogorov spectral constant associated with $C_2 = 4^{2/3}$ through Eqs.~\eqref{Kolm_corr} and~\eqref{eq:energy_spectrum}:
\bea
C_K = \frac{55}{27}\frac{1}{\Gamma(1/3)}\,C_2 \approx 1.916,
\eea
with $\Gamma(\cdot)$ denoting the Euler Gamma function. The mild deviations in spectral amplitude and local slope visible at low wavenumbers ($k \approx 1/\lambda_F$), immediately preceding the onset of the inertial subrange, are a direct signature of the large-scale Gaussian forcing acting at scale $\lambda_F$.

\bigskip

\subsection{Lagrangian Relative Dispersion and Finite-$R_\lambda$ Richardson Constant}
Using the six converged stationary longitudinal correlations $f(r)$ as Eulerian inputs, we evaluate Lagrangian relative dispersion by integrating the stochastic separation equation (Eq.~\eqref{eq:sde_separation}) from an initial separation $r(0) = 4\eta_k$ (where $\eta_k = (\nu^3/\varepsilon)^{1/4}$ is the Kolmogorov dissipation length scale) via the separation-of-variables and formal-inversion procedure formulated in Section~\ref{sec:richardson_identification}. Ensemble averaging $[r(t, \omega)]^2$ over the uniform distribution of $\omega \in (-2, 4)$ yields the mean-square pair separation $\avg{r^2(t)}$, from which the instantaneous scaling exponent $m(t)$ and compensated Richardson function $g_{\mathrm{eff}}(t)$ (Eq.~\eqref{eq:plateau_diagnostics}) are extracted.

\begin{figure}[h!]
\centering
\includegraphics[width=160mm,height=80mm]{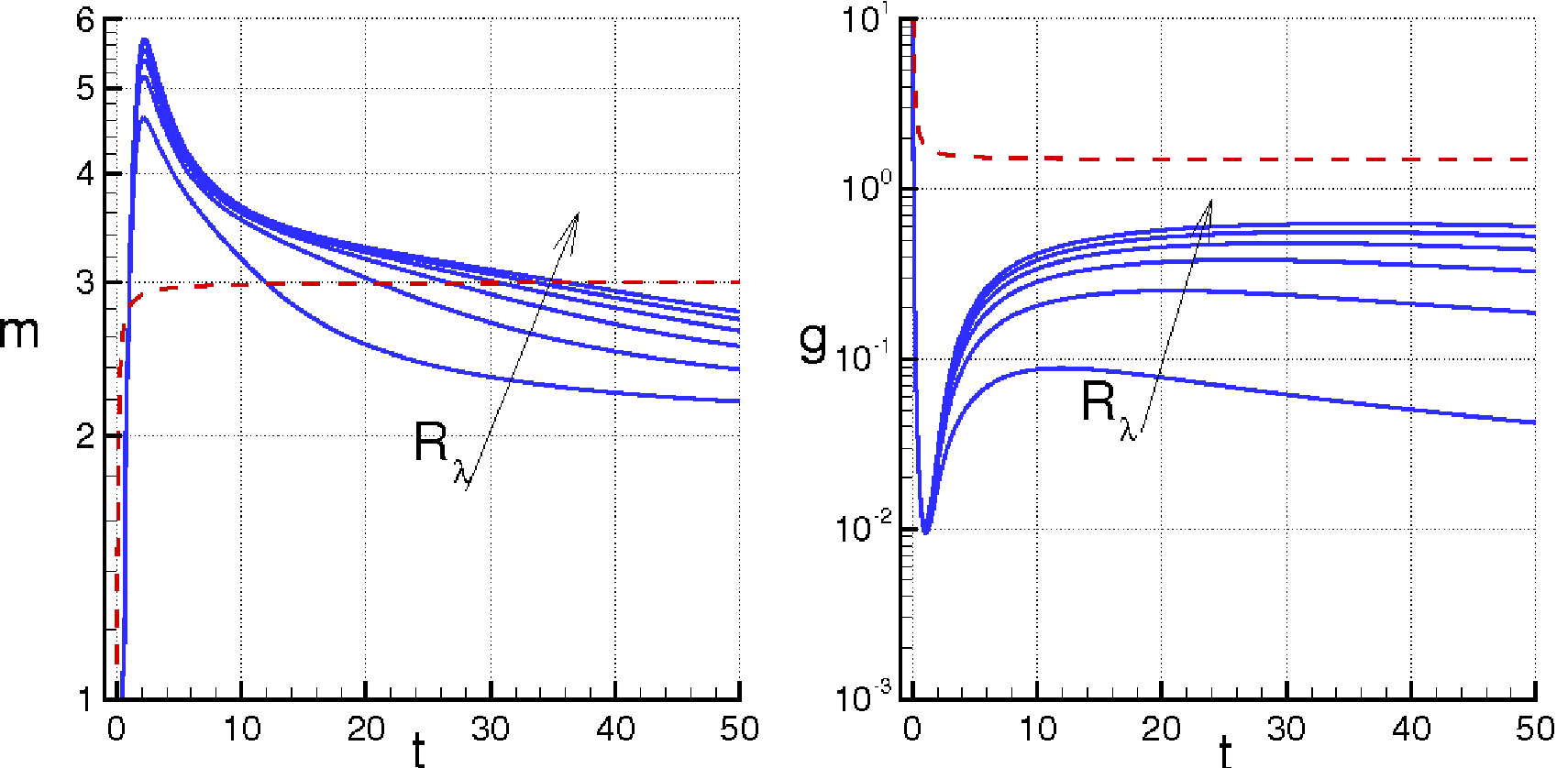}
\caption{Temporal evolution of (a) the instantaneous scaling exponent $m(t)$ and (b) the compensated Richardson constant $g_{\mathrm{eff}}(t)$ obtained from the converged stationary correlations at $R_\lambda = 221, 506, 716, 868, 990, 1088$ (solid blue curves), compared with the asymptotic Kolmogorov correlation benchmark ($C_2 = 4^{2/3}$, red dashed curves).}
\label{figura_4}
\end{figure}

Figure~\ref{figura_4} compares the time histories of $m(t)$ and $g_{\mathrm{eff}}(t)$ obtained for the six stationary finite-$R_\lambda$ correlations (solid blue curves) against the asymptotic benchmark computed from the idealized Kolmogorov inertial-range correlation $1 - f(r) = \frac{C_2}{2u^2}(\varepsilon r)^{2/3}$ with $C_2 = 4^{2/3}$ (red dashed curves). For the asymptotic Kolmogorov benchmark, both diagnostics exhibit a wide, flat plateau with $m(t) \simeq 3$ and $g_{\mathrm{eff}}(t) \simeq \frac{10}{27}C_2^{3/2} = \frac{40}{27} \approx 1.48$, confirming the exact analytical prediction of Section~\ref{sec:Dynamical Renormalization} and verifying the accuracy of the numerical inversion scheme.
For the finite-$R_\lambda$ stationary correlations, $m(t)$ and $g_{\mathrm{eff}}(t)$ likewise develop well-defined inertial-range plateaus whose duration expands systematically with increasing $R_\lambda$. Across the six final stationary states ($R_\lambda = 221$ to $1088$), the extracted Richardson constant increases monotonically from $g \simeq 0.088$ at $R_\lambda = 221$ up to $g \simeq 0.64$ at $R_\lambda = 1088$. Specifically, within the high-Reynolds-number regime $800 < R_\lambda \le 1088$ ($R_\lambda = 868, 990, 1088$), the scaling exponent remains tightly locked at $m \simeq 3$ over an extended observation window while the Richardson constant stabilizes in the range $g \simeq 0.45\text{--}0.63$. These finite-$R_\lambda$ values are in excellent agreement with established high-resolution direct numerical simulations and laboratory particle-tracking measurements of three-dimensional isotropic turbulence~\cite{Yeung1994, OttMann2000, BoffettaSokolov2002, IshiharaKaneda2002, Bourgoin2006, Sawford2008, SalazarCollins2009}, which consistently report $g \approx 0.5\text{--}0.6$ at comparable Reynolds numbers. Furthermore, the pronounced gap between the finite-$R_\lambda$ estimates ($g \simeq 0.45\text{--}0.64$) and the asymptotic Kolmogorov limit ($g = 40/27 \approx 1.48$) demonstrates how finite-Reynolds-number truncation of the inertial range—together with dissipative smoothing at small scales and forcing saturation at large scales—moderates the effective pair-dispersion rate relative to the idealized $R_\lambda \to \infty$ asymptote.

\bigskip

\section{Conclusion}
\label{sec:conclusion}

We have shown that the coincidence of Eulerian and Lagrangian mean relative kinetic energies in incompressible turbulence is fundamentally an expression of \textbf{Parseval--Plancherel's identity} in the Hilbert space $L^2$. Because an incompressible flow induces an isometric change of functional basis (a unitary, measure-preserving Koopman transformation) on square-integrable observables, the quadratic $L^2$ norm of relative velocities is strictly conserved across representations without requiring spatial homogeneity or isotropy. Within this general framework, specializing to the idealized benchmark of homogeneous and isotropic turbulence (HIT) allows kinematic deformation operators and spherical shell-crossing ensembles with Kac--Rice transit-time weighting to project the six-dimensional two-point dynamics onto a common scalar separation scale $r$, demonstrating that both energies reduce to the same function ${\cal G}(r)r^2$. Outside the quadratic $L^2$ structure, in non-Hilbertian Banach spaces $L^p$ ($p \neq 2$), the loss of Hilbert-space inner-product invariance and unitarity exposes $L^p$ moments to cumulative strain-rate alignment, the Lagrangian arrow of time, and multifractal intermittency.

Furthermore, grounding this $L^2$ energy invariance in Parseval's theorem rather than spatial symmetry carries profound physical significance for understanding, closing, and numerically computing the turbulent cascade:
\begin{enumerate}
\item \textbf{Universality of the Trajectory-Divergence Engine:} By virtue of Lagrangian Lyapunov alignment statistics (in the spirit of Oseledets~\cite{Oseledets1968} and Ott~\cite{Ott1989, Ott2002}), the presence of a finite relative kinetic energy inevitably drives the alignment of material separation vectors with extensional strain directions, producing the trajectory divergence that acts as the primary physical engine of inter-scale energy transfer in turbulence. Because Parseval invariance holds for any incompressible flow, this trajectory-divergence mechanism is universal and independent of homogeneity and isotropy, consistent with the ubiquity of energy cascades in real, anisotropic, and inhomogeneous flows.

\item \textbf{Bifurcation-Driven Closures and Richardson's Dispersion Law in HIT:} Building directly on this mechanism within the idealized HIT benchmark, the author~\cite{deDivitiis2026} demonstrated that the central dynamical driver of the statistical closure is the \textbf{Lagrangian bifurcation rate}, which is orders of magnitude larger than the classical Lagrangian Lyapunov exponents and generates a finite spectral gap in the Liouville operator. Once this rapid bifurcation-induced spectral gap decorrelates the Eulerian velocity field from Lagrangian relative positions, equating the Eulerian and Lagrangian relative kinetic energies links the two-point velocity correlation directly to the mean finite-scale Lyapunov separation rate. Accounting for the asymmetric uniform distribution of finite-scale Lyapunov exponents---arising from extensional vector alignment under incompressibility together with the statistical indistinguishability of homogeneous and isotropic realizations---bridges the $p=2$ energy budget with the $p=1$ radial drift. In the inertial subrange, this demonstrates that Kolmogorov's $r^{2/3}$ scaling law and Richardson's $t^3$ pair-dispersion law are two sides of the same coin: by equating the Eulerian and Lagrangian mean relative kinetic energies via Parseval's identity, the nondiffusive closures proposed in \cite{deDivitiis2026} confirm this exact duality, yielding parameter-free closures of the von K\'arm\'an--Howarth and Corrsin equations and determining the Richardson constant analytically as $g = \frac{10}{27}C_2^{3/2}$ in terms of the Kolmogorov constant $C_2$. This relation agrees closely with the current literature in both its functional scaling and its quantitative predictions ($g \approx 1.05\text{--}1.15$ for $C_2 \approx 2.0\text{--}2.13$, and asymptotic infinite-$R_\lambda$ values $C_2 = 4^{2/3}$ and $g = \frac{40}{27}$)~\cite{ deDivitiis2026, OttMann2000, SalazarCollins2009, Sawford2001, Sreenivasan1995,  deDivitiis2026_a}.

\item \textbf{Stationary Forced von K\'arm\'an--Howarth Validation and Finite-$R_\lambda$ Dispersion:} Integrating the closed von K\'arm\'an--Howarth equation with large-scale Gaussian forcing across different forcing scales $\lambda_F/\lambda_T(0) = 1\text{--}25$ confirms the convergence to fully developed stationary regimes spanning $R_\lambda = 221\text{--}1088$. In these stationary states, the Eulerian statistics simultaneously recover the dissipative limit $H_3(0) = -3/7$, the inertial-range plateaus $H_3 \simeq 0.20$ and $Q_k \to 4/5$, and the $k^{-5/3}$ energy spectrum with compensated constant $C_K \approx 1.916$. By solving the associated stochastic separation equation through separation of variables and formal inversion over the asymmetric uniform support $\omega \in (-2, 4)$, the numerical procedure reproduces the exact asymptotic benchmark ($m = 3$, $g = \frac{40}{27} \approx 1.48$) when applied to the idealized Kolmogorov correlation, while yielding finite-$R_\lambda$ Richardson constants $g \simeq 0.45\text{--}0.63$ (with $m \simeq 3$) for $800 < R_\lambda \le 1088$, in quantitative agreement with high-resolution DNS and experimental particle-tracking benchmarks~\cite{Yeung1994, OttMann2000, BoffettaSokolov2002, IshiharaKaneda2002, Bourgoin2006, Sawford2008, SalazarCollins2009}.
\end{enumerate}

\bigskip




\section*{Acknowledgments}
This  work received no financial support or dedicated funding from the author's institution or external funding agencies, and was conducted independently 
within the author's academic affiliation using minimal personal resources already available.

\end{document}